\pdfoutput=1
\documentclass[reprint, superscriptaddress, nofootinbib, amsmath, amssymb,aps, onecolumn, prfluids]{revtex4-2}

\newcommand*{\defeq}{\stackrel{\text{def}}{=}}
\usepackage{empheq}
\usepackage{mathrsfs}
\usepackage{bm}

\newcommand\Rey{{\text{Re}}}  \newcommand\Wor{{\text{Wo}}}    

\newcommand{\rd}{\mathrm{d}}
\newcommand{\ri}{\mathrm{i}}
\newcommand{\re}{\mathrm{e}}
\DeclareMathOperator{\Real}{Re}
\DeclareMathOperator{\Imag}{Im}

\usepackage[linkcolor = blue, citecolor = blue, urlcolor = blue, colorlinks = true]{hyperref}

\begin{document}

\title{Reciprocal theorem for elastoinertial rectification of oscillatory flow in a weakly deformable three-dimensional channel}

\author{Shrihari D. Pande}
\affiliation{School of Mechanical Engineering, Purdue University, West Lafayette, Indiana 47907, USA}

\author{Evgeniy Boyko}
\affiliation{Faculty of Mechanical Engineering, Technion -- Israel Institute of Technology, Haifa 3200003, Israel}

\author{Ivan C. Christov}
\email[Email address for correspondence: ]{christov@purdue.edu}
\homepage{http://tmnt-lab.org}
\affiliation{School of Mechanical Engineering, Purdue University, West Lafayette, Indiana 47907, USA}

\date{December 30, 2026}

\begin{abstract}
Oscillatory flows in deformable channels generate a steady (rectified) flow by coupling wall compliance with geometric and inertial nonlinearities. We use the Lorentz reciprocal theorem to calculate the rectified flow for a slender three-dimensional channel with a rectangular cross-section and a deformable top wall, at arbitrary Womersley number and cross-sectional aspect ratio. Taking the steady flow in the undeformed rigid channel as the auxiliary problem and using a perturbation expansion for weak compliance, we obtain an identity that relates the cycle-averaged flow rate and pressure drop, to first order in compliance, to integrals of the primary oscillatory flow alone. This integral relation gives the streaming flow rate under pressure control and the streaming pressure drop under flow-rate control. The streaming pressure drop (or flow rate) is decomposed into the sum of a contribution from the effective slip at the undeformed wall position, which is explicit, and a contribution from advective inertia, which reduces to quadratures of known functions in the shallow limit and otherwise requires the solution of one linear problem on the cross-section, obtained here by the finite element method. The elastoviscous number enters only through the complex wavenumber of the primary pressure. We show that confining sidewalls lower the streaming flow rate at small Womersley numbers and weaken its peaks, and that the peaks at larger Womersley numbers correspond to standing pressure waves, whose locations we estimate in closed form. 
\end{abstract}

\maketitle

\section{Introduction}
\label{sec:intro}

Oscillatory flows through deformable channels are increasingly used in microfluidics \cite{stoecklein2019nonlinear,dincau2020pulsatile,xia2021nonlinear,battat2022nonlinear,mudugamuwa2025periodic}, where compliant components achieve frequency conversion and flow control \cite{leslie2009frequency,begley2009periodic,biviano2022smoothing}, and they are central to physiological transport (see the reviews \cite{grotberg2004biofluid,heil2011fluid,pedley2015flow}). Here, we focus on rectangular channels with a deformable wall, which are common in PDMS-based microfluidics \cite{gervais2006flow,OYE13,christov2018flow,mehboudi2019experimental}.
Steady flow driven by oscillatory forcing through the fluid's advective nonlinearity is a familiar form of \emph{acoustic streaming} \cite{riley2001steady,friend2011microscale,bruus2012acoustofluidics2}, where it is computed via a second-order, time-averaged expansion and depends sensitively on how the oscillating wall enters the second-order problem \cite{nama2017acoustic,kshetri2025consistent}. There, the wall motion is prescribed, and the forcing is acoustic.
\citet{pande2023oscillatory} observed such steady streaming in compliant channels and tubes at low Reynolds number, and \citet{zhang2024elasto} explained the underlying mechanism (and the correct Womersley number dependence) for an axisymmetric tube. They termed it \emph{elastoinertial rectification}, i.e., the generation of a nonzero cycle-averaged flow by zero-mean oscillatory forcing, through the coupling of the conduit's compliance with two nonlinearities: a geometric one, due to the oscillating wall, and the fluid's advective inertia. Rectification also arises in peristaltic pumping, where either the wall displacement \cite{winn2026geometry} or the force on an elastic wall \cite{takagi2011peristaltic} is imposed. Here, by contrast, the wall deforms passively. Earlier analyses of streaming (and rectification) in compliant conduits relied on involved perturbation expansions and mappings of the domain \cite{ling1972nonlinear,wang1992nonlinear}, and more recent work has focused on external flows \cite{bhosale2022soft,cui2024three}. Recently, the theory of \citet{zhang2024elasto} has been extended to two-dimensional \cite{rade2025theory} and shallow three-dimensional channels \cite{huang2025oscillatory}. A related local analysis treats tubes with a nonlinear wall law \cite{aghilinejad2026pulsatile}.

The Lorentz reciprocal theorem (RT) \cite{lorentz1896general,masoud2019reciprocal} offers a way to obtain integrated quantities, such as the flow rate, without solving for the detailed flow, as has been done for particles moving near weakly deformable boundaries \cite{bertin2022soft,rallabandi2024fluid} and for oscillatory flows \cite{zhang1998oscillatory,usman2025small}, including time-averaged streaming forces \cite{fouxon2020fluid,zhang2025time} (see \cite{pande2025reciprocal} and the references therein). It has been used to calculate the flow rate--pressure drop relation of steady flows in weakly deformable channels of arbitrary aspect ratio \cite{boyko2022flow}, and the flow rate of oscillatory flows in two-dimensional channels \cite{pande2025reciprocal,verma2026oscillatory}. Here, we combine these ideas. We derive an RT for oscillatory flow in a slender three-dimensional channel with a deformable top wall and, from it, an expression for the streaming flow rate (under pressure control) or the streaming pressure drop (under flow-rate control) in terms of the primary flow alone, valid for any cross-sectional aspect ratio. In the shallow limit, the expression reduces to quadratures of known functions. For an arbitrary cross-sectional aspect ratio, it also requires solving one linear problem on the cross-section. We use it to show how confining sidewalls change the streaming flow rate, and that its peaks at larger Womersley numbers are standing pressure waves along the channel.

\section{Problem formulation and construction of the reciprocal theorem}
\label{sec:RT_construct}

\begin{figure}[t]
    \centering
    \includegraphics[width=0.9\textwidth]{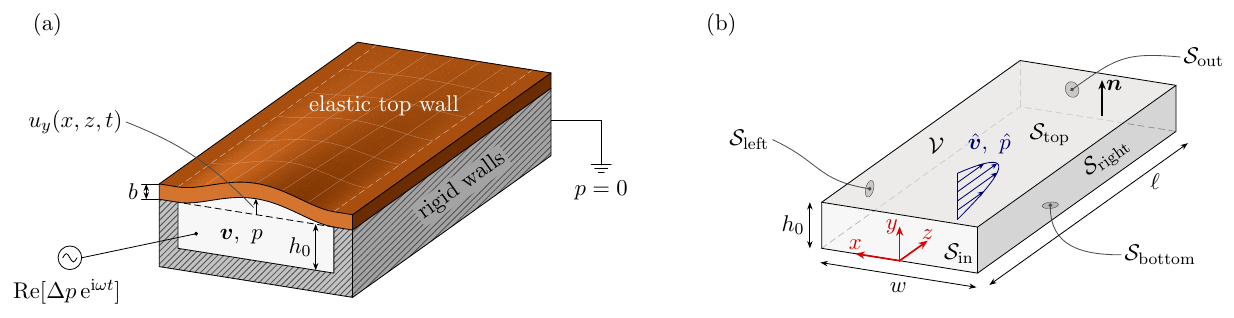}
    \caption{Schematic illustration of the geometries considered: (a) a three-dimensional deformable channel of length $\ell$, width $w$, and undeformed height $h_0$, whose top wall of thickness $b$ deforms by $u_y(x,z,t)$, while the bottom and side walls are rigid; (b) a rigid channel of rectangular cross-section with the same undeformed dimensions, on which the auxiliary (``hat'') problem is posed. The channel is slender, $\ell \gg h_0, w$. In (a), an oscillatory viscous flow is driven by an imposed pressure difference, $\Real[\Delta p\, \re^{\ri \omega t}]$ (or flow rate), with the outlet ($z=\ell$) pressure setting the gauge. The notation for the surfaces bounding the undeformed fluid domain $\mathcal{V}$, used in the reciprocal theorem, is shown in (b).}    \label{fig:schematic}
\end{figure}

Consider the oscillatory flow of a Newtonian fluid in a three-dimensional compliant channel of length $\ell$, width $w$, and undeformed height $h_0$, as shown in figure~\ref{fig:schematic}(a). The top wall, of thickness $b$, is deformable, while the bottom wall and the lateral sidewalls are rigid. We assume that the channel is slender, $h_0 \ll \ell$ and $w \ll \ell$, but not necessarily shallow, i.e., $h_0/w$ may be $\mathrm{O}(1)$. An imposed oscillatory pressure difference of amplitude $\Delta p$ (or an imposed oscillatory flow rate of amplitude $q_0$) and frequency $\omega$ drives the viscous flow, producing a velocity field $\bm{v}$ and a pressure distribution $p$. In this context, we study how wall compliance affects time-averaged quantities, such as flow rate and pressure drop.

The unsteady Navier--Stokes equations that govern this flow are
\begin{equation}
    \bm{\nabla}\bm{\cdot}\bm{v}=0,\qquad\bm{\nabla}\bm{\cdot}\bm{\sigma}_{f}=\rho_{f}\frac{\partial\bm{v}}{\partial t}
    +\rho_f\bm{v}\bm{\cdot}\bm{\nabla}\bm{v}
    \qquad\text{with}\qquad
    \bm{\sigma}_{f}=-p\bm{I}+2\mu_f\bm{E},
    \label{Continuity+Momentum Gen}
\end{equation}
where $\bm{I}$ is the identity tensor, $\bm{E}=\tfrac{1}{2}[\bm{\nabla}\bm{v}+(\bm{\nabla}\bm{v})^\top]$ is the rate-of-strain tensor, $\mu_f$ is the fluid's dynamic viscosity, and $\rho_{f}$ is the fluid's density. We recently demonstrated that, for oscillatory flows in rigid channels, the RT can be used to pair an oscillatory flow with a steady one in the same geometry, so that features of the former can be calculated knowing only the latter \cite{pande2025reciprocal}. Here, we proceed in a similar fashion. To this end, let $\hat{\bm{v}}$ and $\hat{p}$ represent a \emph{steady} flow problem posed on the \emph{undeformed domain} $\mathcal{V} = \{ |x| \le w/2,\ 0 \le y \le h_0,\ 0 \le z \le \ell \}$, with no slip on all four walls, as shown in figure~\ref{fig:schematic}(b). Importantly, such a flow, $\hat{\bm{v}} = \hat{v}_z(x,y)\,\bm{e}_z$, lacks both unsteady and advective inertia identically: $\partial \hat{\bm{v}}/\partial t =  \hat{\bm{v}}\bm{\cdot}\bm{\nabla}\hat{\bm{v}} \equiv \bm{0}$. This auxiliary (``hat'') problem obeys the steady Stokes equations: 
\begin{equation}
    \bm{\nabla}\bm{\cdot}\hat{\bm{v}}=0,\qquad\bm{\nabla}\bm{\cdot}\hat{\bm{\sigma}}_{f}
    = \bm{0}
    \qquad\text{with}\qquad
    \hat{\bm{\sigma}}_{f}=-\hat{p}\bm{I}+2\mu_f\hat{\bm{E}}.
    \label{Continuity+Momentum Rig}
\end{equation}
As is well established (e.g., \cite[\S3.2]{masoud2019reciprocal}), we form the products of the momentum balances in equations~\eqref{Continuity+Momentum Gen} and \eqref{Continuity+Momentum Rig}, with $\hat{\bm{v}}$ and $\bm{v}$, respectively, and use incompressibility and the symmetry of the stress tensor, subtracting the latter from the former, and manipulate the result into 
\begin{equation}
    \bm{\nabla}\bm{\cdot}(\bm{\sigma}_{f}\bm{\cdot}\hat{\bm{v}})-\bm{\nabla}\bm{\cdot}(\hat{\bm{\sigma}}_{f}\bm{\cdot}\bm{v})
    = \rho_{f} \frac{\partial\bm{v}}{\partial t} \bm{\cdot}\hat{\bm{v}} + \rho_f (\bm{v}\bm{\cdot}\bm{\nabla}\bm{v})\bm{\cdot}\hat{\bm{v}} .
    \label{RT Step 1}
\end{equation}

Now, we integrate equation~\eqref{RT Step 1} over the entire fluid volume $\mathcal{V}$ bounded by the top, bottom, and side walls in the undeformed state ($\mathcal{S}_{\rm top}$, $\mathcal{S}_{\rm bottom}$, $\mathcal{S}_{\rm left}$, and $\mathcal{S}_{\rm right}$), and by the inlet and outlet cross-sections ($\mathcal{S}_{\rm in}$ at $z=0$ and $\mathcal{S}_{\rm out}$ at $z=\ell$), as shown in figure~\ref{fig:schematic}(b), with $\bm{n}$ the outward unit normal
to $\mathcal{V}$. Then, applying the divergence theorem over the fluid domain $\mathcal{V}$ leads to an RT in the form 
\begin{multline}
    \underbrace{\iint_{\mathcal{S}_{\mathrm{in}}} \big(\bm{n}\bm{\cdot}\bm{\sigma}_{f}\bm{\cdot}\hat{\bm{v}}  - \bm{n}\bm{\cdot}\hat{\bm{\sigma}}_f\bm{\cdot}\bm{v} \big) \,\rd S}_{\text{at inlet,}~z=0}
    \; + \; 
    \underbrace{\iint_{\mathcal{S}_{\mathrm{out}}} \big(\bm{n}\bm{\cdot}\bm{\sigma}_{f}\bm{\cdot}\hat{\bm{v}} - \bm{n}\bm{\cdot}\hat{\bm{\sigma}}_f\bm{\cdot}\bm{v} \big) \,\rd S}_{\text{at outlet,}~z=\ell} \\
    - \underbrace{\iint_{\mathcal{S}_{\mathrm{top}}} \bm{n}\bm{\cdot}\hat{\bm{\sigma}}_f\bm{\cdot}\bm{v} \,\rd S}_{\text{along ``virtual'' wall,}~y=h_0} 
    \; = \; 
    \underbrace{\iiint_\mathcal{V} \left[\rho_{f} \frac{\partial\bm{v}}{\partial t} \bm{\cdot}\hat{\bm{v}} + \rho_f (\bm{v}\bm{\cdot}\bm{\nabla}\bm{v})\bm{\cdot}\hat{\bm{v}} \right] \rd V}_{\text{volumetric terms}}.
    \label{RT Step 2}
\end{multline}
No slip, $\hat{\bm{v}} = \bm{v} = \bm{0}$ at the rigid walls ($y=0$ and $x=\pm w/2$), eliminates the integrals over $\mathcal{S}_{\rm bottom}$, $\mathcal{S}_{\rm left}$, and $\mathcal{S}_{\rm right}$, while no slip of the auxiliary flow, $\hat{\bm{v}} = \bm{0}$, on the virtual wall $y=h_0$ (i.e., the undeformed position of the top wall) removes the term $\bm{n}\bm{\cdot}\bm{\sigma}_f\bm{\cdot}\hat{\bm{v}}$ from the integral over $\mathcal{S}_{\rm top}$. As in \cite{pande2025reciprocal} (see also \cite[Appendix~B]{zhang1998oscillatory} and \cite{fouxon2018fundamental,zhang2023unsteady}), the auxiliary problem is steady, so the inertia of the unknown problem remains on the right-hand side of equation~\eqref{RT Step 2} as volumetric terms. An oscillatory auxiliary flow of the same frequency would instead cancel the unsteady term \cite{zhang1998oscillatory,usman2025small}.

To evaluate the term due to wall deformation at the virtual wall $y=h_0$ of $\mathcal{V}$, we assume that the top wall, as shown in figure~\ref{fig:schematic}(a), is a plate, with $b \ll w \ll \ell$, in a state of bending. Then, the in-plane displacements of the fluid--solid interface are $\mathrm{O}(b/w)$ and $\mathrm{O}(b/\ell)$ smaller than the vertical one \cite[\S2.2]{huang2025oscillatory}. Note that this requirement is on the plate's thickness-to-width ratio and is independent of the channel's aspect ratio $\delta = h_0/w$. Neglecting the in-plane displacements, the displacement of the interface is $\bm{u} = u_y(x,z,t)\,\bm{e}_y$, and the interface is located at $y = h(x,z,t) = h_0 + u_y(x,z,t)$. The kinematic boundary condition (BC) at the interface, $\bm{v}|_{y=h} = (D\bm{u}/Dt)|_{y=h}$, where $D/Dt$ is the material derivative, then reduces to $\bm{v}|_{y=h} = (\partial h/\partial t)\,\bm{e}_y$ within the same order of approximation. Since $\bm{v}$ is defined on the deformed fluid domain, while $\mathcal{V}$ is the undeformed one, $\bm{v}$ on $\mathcal{S}_{\rm top}$ is understood in the sense of a domain perturbation about $y=h_0$ \cite{boyko2022flow}. We do not write out the governing equations for the displacement of the elastic top wall, as we do not solve them here. Instead, as in \cite{huang2025oscillatory}, we use previous results based on plate theory \cite{christov2018flow,shidhore2018static}.

\section{Scaling and application of the lubrication approximation}

For slender geometries, the lubrication approximation significantly simplifies the governing equations by reducing the number of non-negligible stress components. To this end, we introduce the dimensionless variables \cite{huang2025oscillatory},
\begin{equation}
    T= \omega t,\quad X=\frac{x}{w},\quad Y=\frac{y}{h_0},\quad Z=\frac{z}{\ell},\quad V_X=\frac{v_x}{\epsilon v_c},\quad V_Y=\frac{v_y}{\epsilon v_c},\quad V_Z=\frac{v_z}{v_c}, \quad P=\frac{p}{p_c}, \quad
    U_Y=\frac{u_y}{u_c},
\label{Non-dimensional variables DefChannel}
\end{equation}
where $\epsilon = h_0/\ell \ll 1$ is the key assumption of a slender geometry and $\delta = h_0/w$ is the cross-sectional aspect ratio. We only require $\epsilon \ll \min(\delta,1)$. Furthermore, $v_c = h_0^2 p_c/(\mu_f \ell) = \epsilon h_0 p_c/\mu_f$ is the characteristic axial velocity scale, $p_c$ is the characteristic pressure scale, namely $p_c = \Delta p$ if the amplitude $\Delta p$ of the inlet pressure is imposed (pressure control), or $p_c = \mu_f \ell q_0/(wh_0^3)$ if the amplitude $q_0$ of the inlet flow rate is imposed (flow-rate control), so that $v_c = q_0/(wh_0)$, and $u_c$ is the characteristic scale of deformation of the top wall ($= w^4p_c/(720D_b)$ under plate theory, where $D_b=Eb^3/[12(1-\nu_s^2)]$ is the bending rigidity of the wall, with Young's modulus $E$ and Poisson's ratio $\nu_s$) \cite{christov2018flow,shidhore2018static,huang2025oscillatory}. For any linearly elastic wall model, $u_c\propto p_c$, and only the prefactor changes \cite{christov2021soft}. Importantly, in these variables, the continuity equation in~\eqref{Continuity+Momentum Gen} becomes
\begin{equation}
    \delta\frac{\partial V_{X}}{\partial X} + \frac{\partial V_{Y}}{\partial Y} + \frac{\partial V_{Z}}{\partial Z} = 0,
    \label{eq:continuity_dimless}
\end{equation}
and, unlike \cite{christov2018flow,martinez2020start}, it is not balanced to have a unit coefficient in front of each term.

Using the dimensionless variables from equation~\eqref{Non-dimensional variables DefChannel} and performing a scaling analysis of the integrands in equation~\eqref{RT Step 2} under the lubrication approximation (i.e., neglecting terms that are of $\mathrm{O}(\epsilon^2)$ and $\mathrm{O}(\epsilon^2/\delta^2)$ \cite{christov2018flow}) as in \cite{boyko2021RT,boyko2022flow}, we obtain
\begin{subequations}
\begin{align}
\left.\bm{n}\bm{\cdot}\bm{\sigma}_{f}\bm{\cdot}\hat{\bm{v}}\right|_{z=0,\,\ell} \, \rd S &\simeq \mp 
    \epsilon \frac{wh_0^2 p_c^2}{\mu_f} 
    \left[-P\hat{V}_Z \right]_{Z=0,\,1} \, \rd X \rd Y ,\\
    \left.\bm{n}\bm{\cdot}\hat{\bm{\sigma}}_{f}\bm{\cdot}\bm{v}\right|_{z=0,\,\ell} \, \rd S &\simeq \mp 
    \epsilon \frac{wh_0^2 p_c^2}{\mu_f} 
    \left[-\hat{P} V_{Z}\right]_{Z=0,\,1} \, \rd X \rd Y ,\\
    \left.\bm{n}\bm{\cdot}\hat{\bm{\sigma}}_{f}\bm{\cdot}\bm{v} \right|_{y=h_0} \, \rd S &\simeq 
    \epsilon \frac{wh_0^2 p_c^2}{\mu_f} 
    \left[-\hat{P} V_{Y} + \frac{\partial \hat{V}_Z}{\partial Y}V_{Z}\right]_{Y=1} \, \rd X \rd Z,\\
    \rho_{f} \frac{\partial\bm{v}}{\partial t} \bm{\cdot}\hat{\bm{v}} \, \rd V &\simeq \rho_f v_c^2 \omega w h_0 \ell \frac{\partial V_Z}{\partial T} \hat{V}_Z \, \rd X \rd Y \rd Z,\\    \rho_f (\bm{v}\bm{\cdot}\bm{\nabla}\bm{v})\bm{\cdot}\hat{\bm{v}}\,\rd V & \simeq \rho_f v_c^3 w h_0 \left[ \delta V_X \frac{\partial V_Z}{\partial X} + V_Y \frac{\partial V_Z}{\partial Y} + V_Z \frac{\partial V_Z}{\partial Z} \right] \hat{V}_Z \, \rd X \rd Y \rd Z .
\end{align}\label{Scaling DEfChannel}\end{subequations}

Under lubrication theory, the pressures $P$ and $\hat{P}$ do not vary with $X$ or $Y$ \cite{christov2018flow}. Further, the outlet boundary condition requires $P|_{Z=1} = \hat{P}|_{Z=1} = 0$. Consequently, $P|_{Z=0} = \Delta P$ and $\hat{P}|_{Z=0} = \Delta\hat{P}$. Since the auxiliary problem is linear, we set $\Delta\hat{P} = 1$ without loss of generality. Substituting the latter relations and equations~\eqref{Scaling DEfChannel} into equation~\eqref{RT Step 2}, and recalling that $\int_0^1 \int_{-1/2}^{+1/2} \hat{V}_Z |_{Z=0} \,\rd X \rd Y \equiv \hat{Q}$ and $\int_0^1 \int_{-1/2}^{+1/2} V_{Z} |_{Z=0} \,\rd X \rd Y \equiv Q|_{Z=0}$, we obtain
\begin{empheq}[box=\fbox]{multline}
    \Delta P\, \hat{Q} - Q|_{Z=0}
    + \overbrace{\int_0^1 \int_{-1/2}^{+1/2} \Bigg[ \hat{P} V_{Y} - \frac{\partial \hat{V}_Z}{\partial Y}V_{Z}\Bigg]_{Y=1} \rd X \rd Z}^{\text{due to channel's compliance}} 
    = \overbrace{\Wor^2 \int_0^1 \int_0^1 \int_{-1/2}^{+1/2} \frac{\partial V_Z}{\partial T} \hat{V}_Z \,\rd X \rd Y \rd Z}^{\text{due to flow's unsteady inertia}} \\
    + \underbrace{\Wor^2 \frac{\beta}{\gamma}  \int_0^1 \int_0^1 \int_{-1/2}^{+1/2} \left( \delta V_X\frac{\partial V_Z}{\partial X} + V_Y \frac{\partial V_Z}{\partial Y} + V_Z \frac{\partial V_Z}{\partial Z} \right) \hat{V}_Z \,\rd X \rd Y \rd Z}_{\text{due to flow's advective inertia}}.
    \label{eq:recipro_lubri_dimless}
\end{empheq}
Equation~\eqref{eq:recipro_lubri_dimless} relates the flow rates and pressure drops of the two problems. 
Here, we have introduced the Womersley number $\Wor = h_0 \sqrt{\rho_f \omega /\mu_f}$ \cite{womersley1955method}. Following \citet{zhang2024elasto} (see also \cite{elbaz2014dynamics}), we have introduced the \emph{elastoviscous} number $\gamma = u_c\omega/(\epsilon v_c) = w^4\ell^2\mu_f\omega/(720 D_b h_0^3)$. Following \citet{christov2021soft}, we have also introduced the compliance number $\beta = u_c/h_0 = w^4 p_c/(720 D_b h_0)$. Since $u_c \propto p_c$, $\gamma$ is independent of the driving pressure, while $\beta$ is proportional to it. Their ratio is $\beta/\gamma = \epsilon v_c/(h_0\omega) = \epsilon^2 p_c/(\mu_f\omega)$. Then, the coefficient of the advective-inertia term in equation~\eqref{eq:recipro_lubri_dimless} is $\Wor^2\beta/\gamma = \epsilon\Rey$, where $\Rey = \rho_f v_c h_0/\mu_f$ is the Reynolds number and $\epsilon\Rey$ is the effective (lubrication) one \cite{pande2023oscillatory}. Thus, at fixed $\Wor$ and $\gamma$, this term is $\mathrm{O}(\beta)$. In other words, the weak compliance limit is the weak advective-inertia limit, and both are jointly controlled by the same small parameter, $\beta$. 

\section{The auxiliary problem}
\label{sec:hat_problem}

The auxiliary (``hat'') problem is steady, pressure-driven flow in a rigid rectangular channel (figure~\ref{fig:schematic}(b)). In terms of the dimensionless variables from \eqref{Non-dimensional variables DefChannel}, its well-known solution \cite{bruus2008book,boyko2022flow} is
\begin{multline}
    \hat{V}_{Z}(X,Y) = \frac{1}{2}(1-Y)Y-\frac{4}{\pi^{3}}\sum_{n=1}^{\infty}\frac{1}{(2n-1)^{3}}\frac{\cosh[(2n-1)\pi X/\delta]}{\cosh[(2n-1)\pi/(2\delta)]}\sin[(2n-1)\pi Y],\\
    \hat{P}(Z) = 1-Z,
    \qquad\hat{Q}=\frac{1-\chi(\delta)}{12},
    \qquad\text{where}\;\;\chi(\delta)=\frac{192}{\pi^{5}}\sum_{n=1}^{\infty}\frac{1}{(2n-1)^{5}}\delta\tanh\left[\frac{(2n-1)\pi}{2\delta}\right].
\label{eq:hat_prob_sol}
\end{multline}
From equation~\eqref{eq:hat_prob_sol}, the shear rate of the auxiliary problem at the top wall is
\begin{equation}
    \left. \frac{\partial \hat{V}_{Z}}{\partial Y} \right|_{Y=1}
    = -\frac{1}{2} + \frac{4}{\pi^{2}}\sum_{n=1}^{\infty}\frac{1}{(2n-1)^{2}}
      \frac{\cosh[(2n-1)\pi X/\delta]}{\cosh[(2n-1)\pi/(2\delta)]},
    \label{eq:hat_wall_shear}
\end{equation}
which vanishes at the sidewalls, $X = \pm 1/2$, and tends to $-1/2$ away from them as $\delta \to 0$.

\section{The unknown problem}

\subsection{Perturbation expansion for weak compliance}

For the unknown problem, we proceed by a perturbation expansion for weak compliance \cite{boyko2022flow,zhang2024elasto,huang2025oscillatory}, i.e., $\beta\ll1$:
\begin{equation}
    \big\{ \bm{V}, P, U_Y \big\} = \big\{ \bm{V}_0, P_0, U_{Y,0} \big\} + \beta \big\{ \bm{V}_1, P_1, U_{Y,1} \big\} + \mathrm{O}(\beta^2).
    \label{eq:perturbation_expansion}
\end{equation}
Thus, as discussed above, the ``primary'' flow, $\bm{V}_0$ and $P_0$, will be free of advective inertia, which enters at $\mathrm{O}(\beta)$. However, it is \emph{not} the flow in a rigid channel (see section~\ref{app:primary_general}). Meanwhile, $\bm{V}_1$ and $P_1$ represent a ``secondary'' flow that accounts for the coupled effect of deformation of the top wall and the advective inertia generated by the primary flow. Such solutions have been constructed by explicitly solving the coupled elastohydrodynamic problem for a three-dimensional axisymmetric deformable tube \cite{zhang2024elasto}, a three-dimensional shallow channel \cite{huang2025oscillatory}, and a two-dimensional channel bounded by a confined elastic layer \cite{rade2025theory}. Here, we wish to show the usefulness of the RT~\eqref{eq:recipro_lubri_dimless} in providing the time-averaged quantities directly. Under pressure control, $\Delta P_0 = \Delta P = \Real[\mathrm{e}^{\ri T}]$ and $\Delta P_1 = 0$. Under flow-rate control, $Q_0|_{Z=0} = \Real[\mathrm{e}^{\ri T}]$ and $Q_1|_{Z=0} = 0$, while $\Delta P_0$ and $\Delta P_1$ are to be found.

\subsection{Kinematic boundary condition}

With the in-plane displacements of the interface neglected (section~\ref{sec:RT_construct}), the kinematic BC reduces to three independent BCs \cite[\S2.2--2.3]{huang2025oscillatory}: $V_X = V_Z = 0$ and $V_Y = \gamma\,\partial U_Y/\partial T$ at $Y = 1 + \beta U_Y$. Expanding each in a Taylor series about $Y=1$ (domain perturbation) and using \eqref{eq:perturbation_expansion}, we obtain
\begin{subequations}\label{eq:kinematic_bc_by_order}
    \begin{alignat}{3}
        \mathrm{O}(1):\qquad && V_{X,0}|_{Y=1} &= 0, \label{eq:kinematic_bc_hatVxY1}\\
        && V_{Z,0}|_{Y=1} &= 0, \label{eq:kinematic_bc_hatVzY1}\\
        && V_{Y,0}|_{Y=1} &= \gamma \frac{\partial U_{Y,0}}{\partial T}, \label{eq:kinematic_bc_hatVyY1}\\
        \mathrm{O}(\beta):\qquad && \left.\frac{\partial V_{X,0}}{\partial Y}\right|_{Y=1} U_{Y,0} + V_{X,1}|_{Y=1} &= 0,
        \label{eq:kinematic_bc_hatVx1Y1}\\
        && \left.\frac{\partial V_{Z,0}}{\partial Y}\right|_{Y=1} U_{Y,0} + V_{Z,1}|_{Y=1} &= 0,
        \label{eq:kinematic_bc_hatVz1Y1}\\
        && \left.\frac{\partial V_{Y,0}}{\partial Y}\right|_{Y=1} U_{Y,0} + V_{Y,1}|_{Y=1} &= \gamma \frac{\partial U_{Y,1}}{\partial T}.
        \label{eq:kinematic_bc_hatVy1Y1}
    \end{alignat}
\end{subequations}
By the continuity equation~\eqref{eq:continuity_dimless} at $\mathrm{O}(1)$, $\partial V_{Y,0}/\partial Y = -\delta \partial V_{X,0}/\partial X - \partial V_{Z,0}/\partial Z$, and since $V_{X,0}$ and $V_{Z,0}$ vanish everywhere on $Y=1$ by \eqref{eq:kinematic_bc_hatVxY1} and \eqref{eq:kinematic_bc_hatVzY1}, the first term in \eqref{eq:kinematic_bc_hatVy1Y1} is zero, leaving
$V_{Y,1}|_{Y=1} = \gamma \partial U_{Y,1}/\partial T$.

\subsection{Reciprocal theorem at each order}

Next, we introduce the perturbation expansion~\eqref{eq:perturbation_expansion} into the RT~\eqref{eq:recipro_lubri_dimless}. At $\mathrm{O}(1)$, upon also using the BCs~\eqref{eq:kinematic_bc_hatVzY1} and \eqref{eq:kinematic_bc_hatVyY1}, we obtain
\begin{equation}
    \Delta P_0\, \hat{Q} - Q_0 |_{Z=0}
    + \gamma \int_0^1 \int_{-1/2}^{+1/2} \hat{P} \frac{\partial U_{Y,0}}{\partial T} \, \rd X \rd Z 
    = \Wor^2 \int_0^1 \int_0^1 \int_{-1/2}^{+1/2} \frac{\partial V_{Z,0}}{\partial T} \hat{V}_Z \,\rd X \rd Y \rd Z.
    \label{eq:recipro_lubri_dimless_order_1}
\end{equation}
Equation~\eqref{eq:recipro_lubri_dimless_order_1} is not needed to determine the streaming flow rate below, but it is an exact identity that the primary flow solution (section~\ref{app:primary_general}) must satisfy, and thus serves as a consistency check.

At $\mathrm{O}(\beta)$, upon using the BCs~\eqref{eq:kinematic_bc_hatVz1Y1} and \eqref{eq:kinematic_bc_hatVy1Y1}, the RT~\eqref{eq:recipro_lubri_dimless} yields
\begin{multline}
    \Delta P_1\, \hat{Q} - Q_1|_{Z=0}
    = \int_0^1 \int_{-1/2}^{+1/2} \Bigg[- \gamma  \frac{\partial U_{Y,1}}{\partial T} \hat{P} - \left. \frac{\partial \hat{V}_{Z}}{\partial Y} \right|_{Y=1} \left.\frac{\partial V_{Z,0}}{\partial Y}\right|_{Y=1} U_{Y,0} \Bigg] \, \rd X \rd Z \\
    + \Wor^2 \int_0^1 \int_0^1 \int_{-1/2}^{+1/2} \frac{\partial V_{Z,1}}{\partial T} \hat{V}_Z \, \rd X \rd Y \rd Z \\
    + \frac{\Wor^2}{\gamma}  \int_0^1 \int_0^1 \int_{-1/2}^{+1/2} \left( \delta V_{X,0} \frac{\partial V_{Z,0}}{\partial X} + V_{Y,0} \frac{\partial V_{Z,0}}{\partial Y} + V_{Z,0} \frac{\partial V_{Z,0}}{\partial Z} \right) \hat{V}_Z \, \rd X \rd Y \rd Z.
    \label{eq:recipro_lubri_dimless_order_beta_2}
\end{multline}

\section{The streaming flow rate and pressure drop}

Thanks to the linearization achieved via the domain perturbation expansion, the primary (subscript ``$0$'') quantities can be expressed in terms of \emph{phasors}:
\begin{equation}
    \big\{ V_{X,0}, V_{Y,0}, V_{Z,0}, P_0, U_{Y,0} \big\}
    = \Real\left[ \big\{ V_{X,0,a}, V_{Y,0,a}, V_{Z,0,a}, P_{0,a}, U_{Y,0,a} \big\} \mathrm{e}^{\ri T} \right],
    \label{eq:phasors}
\end{equation}
where the amplitudes of the velocity components depend on $(X,Y,Z)$, $P_{0,a}$ on $Z$, and $U_{Y,0,a}$ on $(X,Z)$ (their expressions are given in section~\ref{app:primary_general} and Appendix~\ref{app:primary_crossflow}). 

Since its forcing is quadratic in the primary flow, the secondary flow (``$1$'' subscripts) has a steady part and a second harmonic. Only the steady part survives the cycle average, $\langle \, \cdot \, \rangle \defeq \frac{1}{2\pi}\int_0^{2\pi} (\,\cdot\,) \,\rd T$, as is typical in streaming problems \cite{riley2001steady}. Thus, the streaming flow rate $\langle Q_1 \rangle$ is the steady part of $Q_1$. By conservation of mass and the periodicity of $U_{Y,1}$, $\langle Q_1 \rangle$ is independent of $Z$, so it can be evaluated at the inlet, $Z=0$, where the RT provides it. Likewise, the streaming pressure drop $\langle \Delta P_1 \rangle$ is the steady part of $\Delta P_1$.

Upon time-averaging equation~\eqref{eq:recipro_lubri_dimless_order_beta_2}, the terms involving $\partial U_{Y,1}/\partial T$ and $\partial V_{Z,1}/\partial T$ vanish, because $\hat{P}$ and $\hat{V}_Z$ are steady and the cycle average of the time derivative of a periodic function is zero. The remaining two terms, due to the channel's compliance and the flow's advective inertia, involve products of phasors of the primary flow, which are evaluated by the standard rule $\langle \mathfrak{w}_1 \mathfrak{w}_2 \rangle = \tfrac{1}{2}\Real[\mathfrak{w}_{1,a}\mathfrak{w}_{2,a}^*]$, where $\mathfrak{w}_{\{1,2\}} = \Real[\mathfrak{w}_{\{1,2\},a} \re^{\ri T}]$ and $^*$ is the complex conjugate (see, e.g., \cite{kshetri2025consistent}).

Thus, the time-averaged version of the RT at $\mathrm{O}(\beta)$~\eqref{eq:recipro_lubri_dimless_order_beta_2} is
\begin{empheq}[box=\fbox]{multline}
    \langle Q_1 \rangle
    - \hat{Q}\, \langle \Delta P_1 \rangle = \overbrace{\int_0^1 \int_{-1/2}^{+1/2} \left. \frac{\partial \hat{V}_{Z}}{\partial Y} \right|_{Y=1} \left\langle \left.\frac{\partial V_{Z,0}}{\partial Y}\right|_{Y=1} U_{Y,0} \right\rangle \, \rd X \rd Z}^{\text{effective slip contribution }} \\
    \underbrace{- \frac{\Wor^2}{\gamma}  \int_0^1 \int_0^1 \int_{-1/2}^{+1/2} \left[ \delta \left\langle V_{X,0} \frac{\partial V_{Z,0}}{\partial X} \right\rangle + \left\langle V_{Y,0} \frac{\partial V_{Z,0}}{\partial Y} \right\rangle + \left\langle V_{Z,0} \frac{\partial V_{Z,0}}{\partial Z} \right\rangle \right] \hat{V}_Z \, \rd X \rd Y \rd Z}_{\text{advective contribution}}.
    \label{eq:recipro_lubri_dimless_order_beta_averaged}
\end{empheq}
Equation~\eqref{eq:recipro_lubri_dimless_order_beta_averaged} holds for either type of flow driving. Under pressure control, $\langle \Delta P_1 \rangle = 0$, and it gives the streaming flow rate $\langle Q_1 \rangle$. Under flow-rate control, $\langle Q_1 \rangle = 0$, and it gives the streaming pressure drop $\langle \Delta P_1 \rangle$. The control type enters the right-hand side only through the primary flow.

All terms in equation~\eqref{eq:recipro_lubri_dimless_order_beta_averaged} can be evaluated using equation~\eqref{eq:hat_prob_sol} and the results in section~\ref{app:primary_general} and Appendix~\ref{app:primary_crossflow}. For example, the wall shear rate $\partial \hat{V}_Z/\partial Y|_{Y=1}$ is given in equation~\eqref{eq:hat_wall_shear} above, while $\partial V_{Z,0}/\partial Y|_{Y=1}$ will be specified in \eqref{eq:wall_shear_3D} below. The effective slip contribution is then given explicitly for any $\delta$. This term is the flux driven by an effective slip velocity at the undeformed wall position, weighted by the auxiliary wall shear rate, as for boundary-driven channel flows \cite[Eq.~(10)]{michelin2015reciprocal}. Meanwhile, the advective contribution requires the primary cross-flow $(V_{X,0}, V_{Y,0})$. The latter is known in closed form only in the shallow limit ($\delta\to0$); otherwise, it is obtained by solving the cross-sectional problem~\eqref{eq:crossflow_problem} numerically (Appendix~\ref{app:primary_crossflow}). The remaining integrals can be evaluated by quadrature.

Note that the reciprocal-theorem result~\eqref{eq:recipro_lubri_dimless_order_beta_averaged} is equivalent, for any $\delta$, to the direct approach of solving for the secondary flow and integrating it over the cross-section (see section~\ref{sec:shallow_limit} for the shallow limit). It is the cycle-averaged axial momentum equation at $\mathrm{O}(\beta)$ projected onto the auxiliary flow $\hat{V}_Z$ and integrated along the channel.  Green's second identity transfers the viscous term onto $\hat{V}_Z$, so that the unknown secondary velocity $\langle V_{Z,1} \rangle$ enters only through its flow rate and its value at the wall, which is known.

\subsection{Axial velocity, deformation, and pressure for arbitrary \texorpdfstring{$\delta$}{delta}}
\label{app:primary_general}

\begin{figure}[t]
    \centering
    \includegraphics[width=0.9\textwidth]{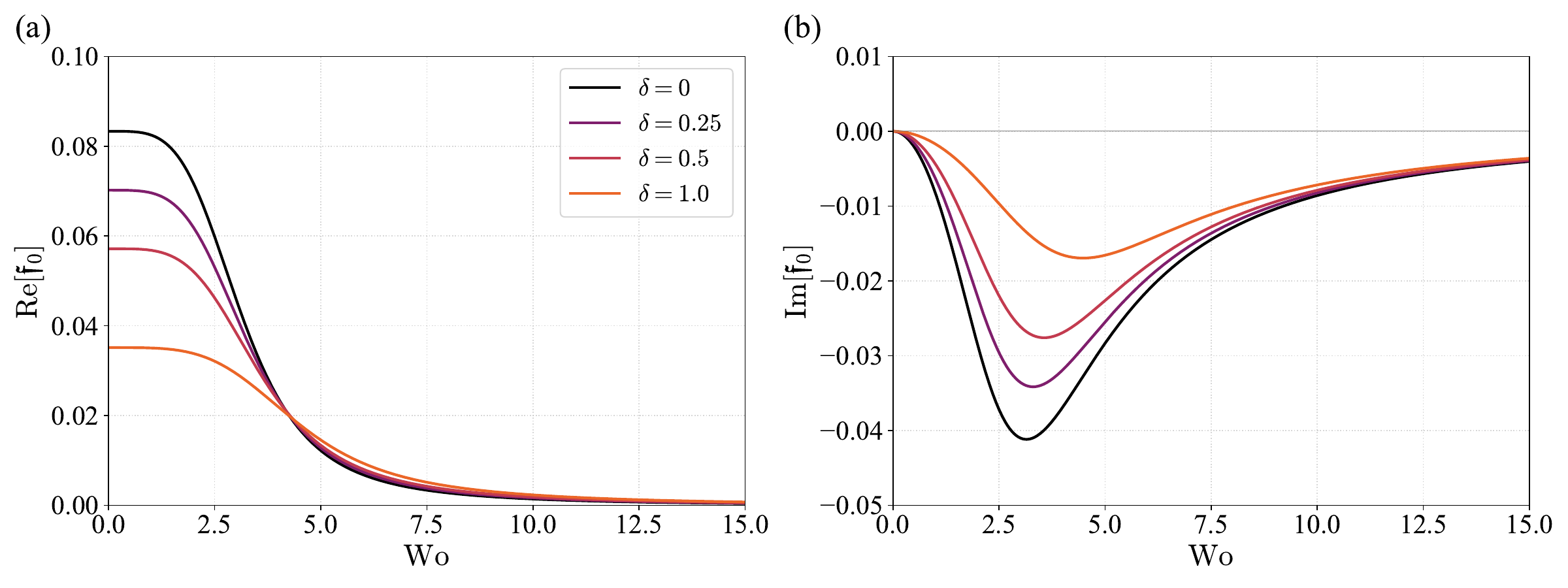}
    \caption{(a) Real and (b) imaginary parts of the flow-rate function $\mathfrak{f}_0(\Wor,\delta)$, for $\delta = 0$ (shallow limit, closed form) and $\delta = 0.25$, $0.5$, $1$ (series). The curves of $\Real[\mathfrak{f}_0]$ cross between $\Wor \approx 4.17$ and $4.35$, beyond which a larger $\delta$ gives a slightly larger $\Real[\mathfrak{f}_0]$. For small $\delta$, $\mathfrak{f}_0$ differs from the shallow limit by $-\delta c_1(\Wor)$, with $c_1 = \sum_{n=1}^{\infty} 16/[(2n-1)^2\pi^2\lambda_n^3]$.}
    \label{fig:f0_Wo_delta}
\end{figure}

\citet{huang2025oscillatory}, following \citet{zhang2024elasto}, found the primary flow for a pressure-controlled scenario in a shallow channel ($\delta \ll 1$). Here, we give the axial velocity, deformation, and pressure for arbitrary $\delta$. In terms of the phasor~\eqref{eq:phasors} amplitudes, the axial velocity obeys 
\begin{equation}
    \ri\Wor^2 V_{Z,0,a} = -\frac{\rd P_{0,a}}{\rd Z} + \nabla_\delta^2 V_{Z,0,a},   
\end{equation}
where $\nabla_\delta^2 \defeq \partial^2/\partial Y^2 + \delta^2 \partial^2/\partial X^2$, with no slip on $Y=0,1$ and $X=\pm1/2$. This is oscillatory flow in a rigid rectangular duct, here with a pressure gradient that varies along the channel. For a constant pressure gradient, the solution is given in \cite[\S6.1]{vedel2012transient} and, in an equivalent two-series form, in \cite{morris2004oscillatory}:
\begin{equation}
    V_{Z,0,a}(X,Y,Z) = \mathfrak{G}(X,Y) \left( -\frac{\rd P_{0,a}}{\rd Z} \right),
    \qquad
    \mathfrak{G}(X,Y) \defeq \sum_{n=1}^{\infty} \frac{4 \sin[(2n-1)\pi Y]}{(2n-1)\pi\lambda_n^2} \left[ 1 - \frac{\cosh(\lambda_n X/\delta)}{\cosh\big(\lambda_n/(2\delta)\big)} \right],
    \label{eq:Vza0_soln_3D}
\end{equation}
where $\lambda_n^2 \defeq (2n-1)^2\pi^2 + \ri\Wor^2$. From equation~\eqref{eq:Vza0_soln_3D}, the shear rate at the top wall, needed in equation~\eqref{eq:recipro_lubri_dimless_order_beta_averaged}, is
\begin{equation}
    \left.\frac{\partial V_{Z,0,a}}{\partial Y}\right|_{Y=1} = - \left(-\frac{\rd P_{0,a}}{\rd Z}\right) \sum_{n=1}^{\infty} \frac{4}{\lambda_n^2} \left[ 1 - \frac{\cosh(\lambda_n X/\delta)}{\cosh\big(\lambda_n/(2\delta)\big)} \right].
    \label{eq:wall_shear_3D}
\end{equation}
Next, integrating over the cross-section, the amplitude of the flow rate is $Q_{0,a} = \mathfrak{f}_0(\Wor,\delta) \left( -\rd P_{0,a}/\rd Z \right)$ with
\begin{equation}
    \mathfrak{f}_0(\Wor,\delta) \defeq \sum_{n=1}^{\infty} \frac{8}{(2n-1)^2\pi^2\lambda_n^2} \left[ 1 - \frac{2\delta}{\lambda_n} \tanh\left(\frac{\lambda_n}{2\delta}\right) \right].
    \label{eq:f0_Wo_delta}
\end{equation}
Equation~\eqref{eq:f0_Wo_delta} is the dimensionless \emph{admittance} corresponding to the exact impedance of \citet{morris2004oscillatory}, whose Eq.~(26) is missing a factor of 2 in front of the sum.
For steady flow, $\mathfrak{f}_0(0,\delta) = [1-\chi(\delta)]/12$, consistent with equation~\eqref{eq:hat_prob_sol}. Figure~\ref{fig:f0_Wo_delta} shows the real and imaginary parts of $\mathfrak{f}_0(\Wor,\delta)$ (see also the related discussion in \cite{morris2004oscillatory}). Confining sidewalls reduce $\Real[\mathfrak f_0]$ at low $\Wor$ and the overall magnitude of $\Imag[\mathfrak f_0]$.

The top-wall deformation does not depend on $\delta$. Using plate theory \cite{christov2018flow,shidhore2018static,huang2025oscillatory}, it is 
\begin{equation}
    U_{Y,0}(X,Z,T) = \mathcal{U}(X) P_0(Z,T),\qquad
    \mathcal{U}(X) \defeq 30 \left(\frac{1}{4} - X^2\right) \left[ \left(\frac{1}{4} - X^2\right) + \frac{\mathscr{T}}{5} \right],
    \label{eq:Ua0_soln}
\end{equation}
where $\mathscr{T} \defeq 10(b/w)^2/(1-\nu_s)$ is a dimensionless thickness parameter, so that $\int_{-1/2}^{+1/2} U_{Y,0} \, \rd X = (1+\mathscr{T}) P_0$. Here, we neglect bending along the channel and the wall's inertia (see the discussion in \cite{boyko2022flow,huang2025oscillatory}). Briefly, relative to the retained terms, the former is $\mathrm{O}(\epsilon^2/\delta^2)$ and the latter is $\mathrm{O}\big(\epsilon^2 \gamma \Wor^2 \rho_s b/(\rho_f h_0)\big)$, where $\rho_s$ is the wall's density. Both are of an order neglected under the lubrication approximation, provided that $\gamma\Wor^2\rho_s b/(\rho_f h_0)$ is not large.

Integrating the continuity equation~\eqref{eq:continuity_dimless} at $\mathrm{O}(1)$ over the cross-section, the first term vanishes by no slip on the sidewalls, the second yields the width-integrated wall velocity by the BC~\eqref{eq:kinematic_bc_hatVyY1} (with no penetration at $Y=0$), and the third yields $\partial Q_0/\partial Z$. Using the width average of equation~\eqref{eq:Ua0_soln}, we obtain, in terms of phasor amplitudes, $\rd Q_{0,a}/\rd Z + \ri\gamma(1+\mathscr{T}) P_{0,a} = 0$. Thus, the primary flow's pressure varies \emph{nonlinearly} with $Z$ (see also \cite{dragon1991oscillatory,rrao1983oscillatory,zhang2024elasto,huang2025oscillatory,rade2025theory}): 
\begin{equation}
    P_{0,a}(Z) = \mathfrak{C}\, \frac{\sinh\big(\kappa(1-Z)\big)}{\sinh \kappa},\qquad \kappa(\Wor,\delta,\gamma,\mathscr{T}) \defeq \sqrt{\frac{\ri\left(1 + \mathscr{T}\right)\gamma}{\mathfrak{f}_0(\Wor,\delta)}}.
    \label{eq:Pa0_soln}
\end{equation}
Here, $\mathfrak{C} = \Delta P_{0,a}$ is the amplitude of the primary pressure drop. Under pressure control, $\mathfrak{C} = 1$. Under flow-rate control, $\mathfrak{C} = (\tanh\kappa)/[\kappa\,\mathfrak{f}_0(\Wor,\delta)]$, for which $Q_{0,a}|_{Z=0} = 1$ (see also \cite[Appendix~B]{rade2025theory}). Note that, with the primary flow given by equations~\eqref{eq:Vza0_soln_3D}, \eqref{eq:Ua0_soln}, and \eqref{eq:Pa0_soln}, the phasor amplitudes of both sides of equation~\eqref{eq:recipro_lubri_dimless_order_1} reduce to $\mathfrak{C}\,[\hat{Q} - \mathfrak{f}_0(\Wor,\delta)]$, as required.

The axial velocity and the deformation are proportional to $P_{0,a}$ or its derivative, and so is the cross-flow $(V_{X,0},V_{Y,0})$, which, apart from a factor $\ri\gamma P_{0,a}$, is independent of $\gamma$ (see Appendix~\ref{app:primary_crossflow}). Consequently, the dependence of both terms of the RT~\eqref{eq:recipro_lubri_dimless_order_beta_averaged} on $Z$ is carried by a single integral of the primary pressure,
\begin{equation}
    \mathcal{A}(\kappa) \defeq \frac{1}{|\mathfrak{C}|^2}\int_0^1 P_{0,a} \left( \frac{\rd P_{0,a}}{\rd Z} \right)^{\!*} \rd Z
    = -\frac{1}{2} + \frac{\ri}{2}\, \frac{(\kappa_i/\kappa_r)\sinh^2 \kappa_r - (\kappa_r/\kappa_i)\sin^2 \kappa_i}{\sinh^2 \kappa_r + \sin^2 \kappa_i},
    \label{eq:A_closed}
\end{equation}
where $\kappa = \kappa_r + \ri\kappa_i$ is the complex wavenumber from equation~\eqref{eq:Pa0_soln} (see also \cite{rade2025theory}), and the RT~\eqref{eq:recipro_lubri_dimless_order_beta_averaged} takes the particularly clean form
\begin{equation}
    \langle Q_1 \rangle - \hat{Q}\, \langle \Delta P_1 \rangle = |\mathfrak{C}|^2\, \Real\big[ \mathcal{A}(\kappa)\, \mathfrak{F}(\Wor,\delta,\mathscr{T}) \big].
    \label{eq:Q1_factorized_general}
\end{equation}
Here, $\mathfrak{F}$ collects the integrals over the cross-section and is given in equation~\eqref{eq:F_general}. Importantly, $\gamma$ and the type of control enter only through $\mathcal{A}(\kappa)$ and $\mathfrak{C}$. Under pressure control, since $\Real[\mathcal{A}] = -\tfrac{1}{2}$ exactly, $\langle Q_1 \rangle = -\tfrac{1}{2}\Real[\mathfrak{F}] - \Imag[\mathcal{A}]\,\Imag[\mathfrak{F}]$.

\subsection{Shallow limit (\texorpdfstring{$\delta \to 0$}{delta -> 0})}
\label{sec:shallow_limit}

In the shallow limit, $\delta\to0$, the cross-sectional problem is not needed, and $\mathfrak{F}$ is explicit. The axial velocity~\eqref{eq:Vza0_soln_3D} reduces to \cite{huang2025oscillatory} 
\begin{equation}
    V_{Z,0,a} = \mathfrak{g}(Y) \left(-\frac{\rd P_{0,a}}{\rd Z}\right), \qquad \mathfrak{g}(Y) \defeq \frac{1}{\ri\Wor^2}\left[1 - \frac{\cos\big(\ri^{3/2}(1-2Y)\Wor/2\big)}{\cos\big(\ri^{3/2}\Wor/2\big)}\right].
    \label{eq:g_shallow}
\end{equation}
Then, the wall shear rate~\eqref{eq:wall_shear_3D} is $(\rd\mathfrak{g}/\rd Y)|_{Y=1}\,(-\rd P_{0,a}/\rd Z)$, and the flow-rate function~\eqref{eq:f0_Wo_delta} is $\mathfrak{f}_0(\Wor,0) = \mathfrak{h}(1)$, where $\mathfrak{h}(Y) \defeq \int_0^Y \mathfrak{g}(Y')\,\rd Y'$. The deformation~\eqref{eq:Ua0_soln} and the pressure~\eqref{eq:Pa0_soln} are unchanged.

Since $V_{Z,0}$ and $\hat{V}_Z$ are independent of $X$, the term involving $V_{X,0}$ in equation~\eqref{eq:recipro_lubri_dimless_order_beta_averaged} drops out. Further, by continuity and no penetration at $Y=0$ \cite{huang2025oscillatory}, $V_{Y,0}$ enters only through its width average,
\begin{equation}
    \int_{-1/2}^{+1/2} V_{Y,0,a}\,\rd X = \kappa^2 P_{0,a}(Z)\,\mathfrak{h}(Y).
    \label{eq:VY_avg_shallow}
\end{equation}
Thus, equation~\eqref{eq:Q1_factorized_general} holds with
\begin{equation}
    \mathfrak{F}(\Wor,0,\mathscr{T}) = (1+\mathscr{T}) \left\{ \frac{1}{4} \left( \left.\frac{\rd \mathfrak{g}}{\rd Y}\right|_{Y=1} \right)^{\!*}
    - \frac{\ri \Wor^2}{2\,\mathfrak{f}_0(\Wor,0)} \int_0^1 \left[ 2 |\mathfrak{g}|^2 \hat{V}_Z + \mathfrak{g}^* \mathfrak{h}\, \frac{\rd \hat{V}_Z}{\rd Y} \right] \rd Y \right\}.
    \label{eq:Q1_factorized}
\end{equation} The two terms in braces are the contributions of effective slip and of advective inertia, respectively. Thus, in the shallow limit, $\mathscr{T}$ enters the streaming flow rate only through the prefactor and $\kappa$, and $\mathfrak{F}(\Wor,0,\mathscr{T})/(1+\mathscr{T})$ is a universal function of $\Wor$. As $\Wor \to 0$, $\mathfrak{F}(\Wor,0,\mathscr{T}) \to -(1+\mathscr{T})/8$ and $\langle Q_1 \rangle \to (1+\mathscr{T})/16$.

In the shallow limit, the direct approach of \citet{huang2025oscillatory} obtains the advective contribution from the secondary axial velocity, which solves a boundary-value problem without a simple closed-form solution. The RT replaces that solution by the quadrature in equation~\eqref{eq:Q1_factorized}. Solving their boundary-value problem numerically with \texttt{solve\_bvp} from SciPy \cite{virtanen2020scipy}, we verified that the two approaches give the same $\langle Q_1 \rangle$ (denoted $\langle\!\langle Q_1 \rangle\!\rangle$ in \cite{huang2025oscillatory}) to within $5\times10^{-9}$ over the range of figure~\ref{fig:streaming} (circles). Thus, in the shallow limit, the RT independently recovers their result.

\section{Discussion}

\begin{figure}[t]
    \centering
    \includegraphics[width=0.9\linewidth]{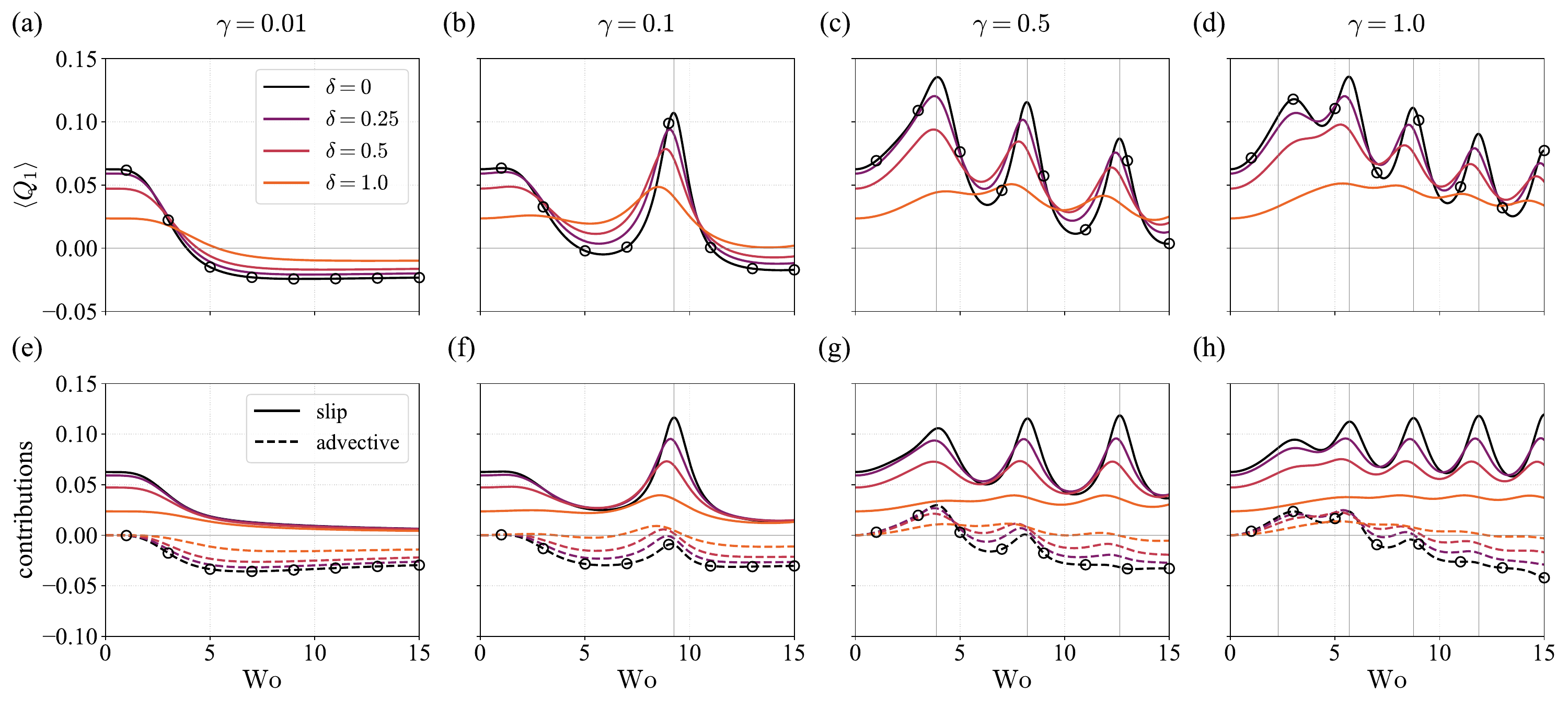}
    \caption{Streaming flow rate $\langle Q_1 \rangle$ under pressure control ($\mathfrak{C} = 1$, $\langle \Delta P_1 \rangle = 0$) from the reciprocal theorem~\eqref{eq:recipro_lubri_dimless_order_beta_averaged}, as a function of the Womersley number $\Wor$, for elastoviscous numbers $\gamma = 0.01$, $0.1$, $0.5$, and $1.0$ (columns, left to right) and channel aspect ratios $\delta = h_0/w$ (colors), with $\mathscr{T} = 0$. Circles on the $\delta = 0$ curves are the direct approach \cite{huang2025oscillatory} (section~\ref{sec:shallow_limit}). Top row: $\langle Q_1 \rangle$. Bottom row: its two contributions, namely the term due to effective slip at the undeformed wall position (solid curves) and the term due to advective inertia (dashed curves), i.e., the first and second terms on the right-hand side of equation~\eqref{eq:recipro_lubri_dimless_order_beta_averaged}, respectively. The curves labeled $\delta = 0$ are the shallow limit, in which the primary flow is known in closed form \cite{huang2025oscillatory}. For $\delta > 0$, the primary cross-flow entering the advective term is obtained by solving the cross-sectional problem~\eqref{eq:crossflow_problem} numerically. Thin vertical lines mark the values of $\Wor$ at which $\kappa_i = m\pi$ ($m = 1, 2, \ldots$) for $\delta = 0$ (see figure~\ref{fig:kappa}).}
    \label{fig:streaming}
\end{figure}

Figure~\ref{fig:streaming} shows the streaming flow rate under pressure control. Its top row shows that confining sidewalls (increasing $\delta$) lower the streaming flow rate at small $\Wor$ and weaken its peaks. The bottom row of figure~\ref{fig:streaming} separates the two contributions to $\langle Q_1 \rangle$. The contribution of effective slip is positive for all parameter values considered. It is the only contribution as $\Wor \to 0$, where the rectification is purely geometric, and it carries the peaks at larger $\Wor$. The contribution of advective inertia vanishes as $\Wor \to 0$ and changes sign with the parameters. For $\gamma = 0.5$ and $1.0$, it is positive at small and moderate $\Wor$, adding to the slip contribution, and turns negative at larger $\Wor$ (later for larger $\delta$). For $\gamma = 0.01$, and for $\gamma = 0.1$ with $\delta \le 0.5$, it is negative over most of the range. This contribution makes $\langle Q_1 \rangle$ negative over a range of $\Wor$ for small $\gamma$, less so as $\delta$ increases. The maximum of the slip contribution and the largest magnitude of the advective contribution, over the range of $\Wor$ shown, decrease as $\delta$ increases, and the net flow reversal seen for $\gamma = 0.01$ is reduced at $\delta = 1$.

\begin{figure}[t]
    \centering
    \includegraphics[width=0.9\linewidth]{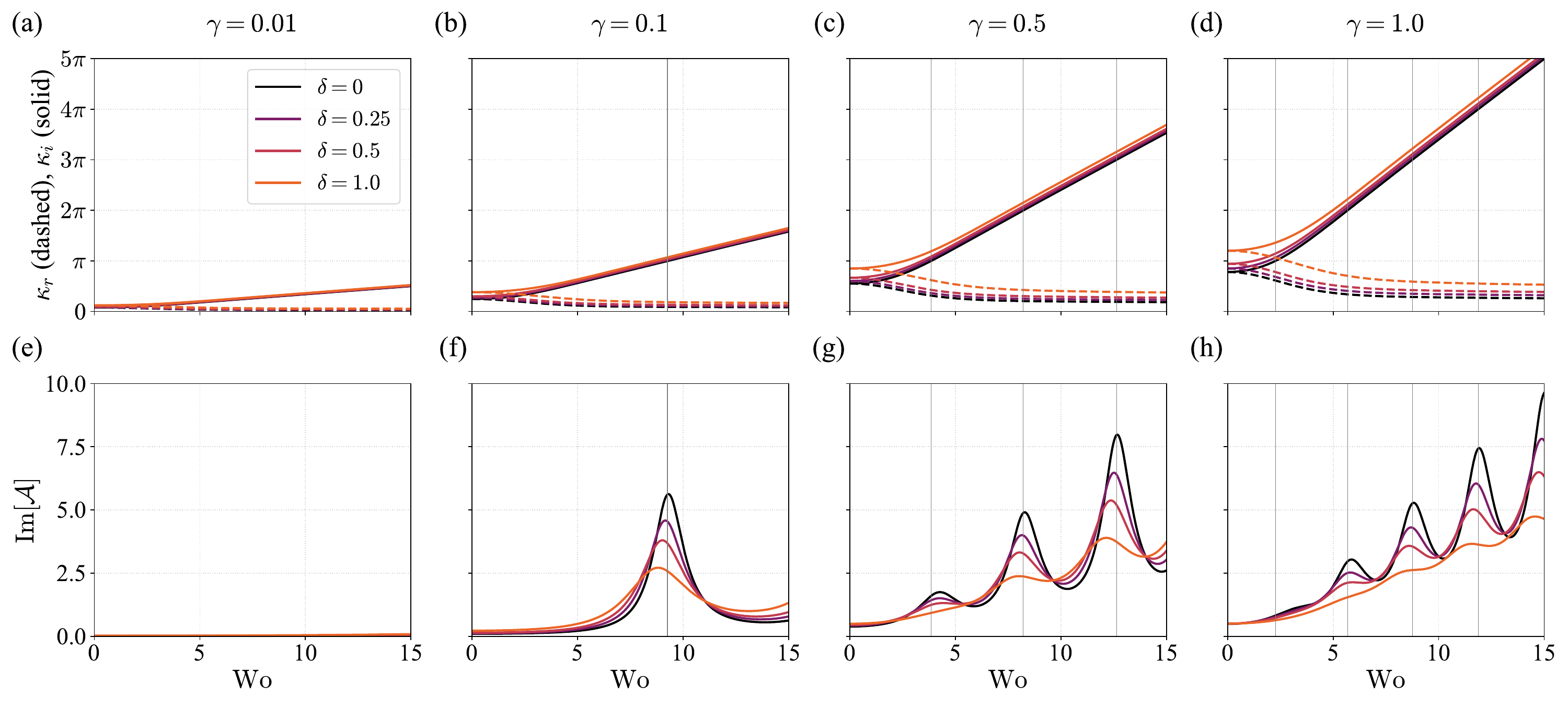}
    \caption{The wavenumber $\kappa = \kappa_r + \ri \kappa_i$ of the primary pressure $P_{0,a} \propto \sinh[\kappa(1-Z)]/\sinh\kappa$, for $\gamma = 0.01$, $0.1$, $0.5$, and $1.0$ (left to right), $\delta = 0$ (black) and $\delta = 0.25$, $0.5$, $1$, with $\mathscr{T} = 0$. Top: $\kappa_r$ (dashed) and $\kappa_i$ (solid); grid lines mark $\kappa_i = \pi, 2\pi, \ldots$. Bottom: $\Imag[\mathcal{A}]$, with $\mathcal{A}$ defined in equation~\eqref{eq:A_closed}. In both rows, thin vertical lines mark the values of $\Wor$ at which $\kappa_i = m\pi$ ($m = 1, 2, \ldots$) for $\delta = 0$. For $\gamma = 0.01$, $\kappa_i < \pi$ over the entire range shown.}
    \label{fig:kappa}
\end{figure}

The peaks of $\langle Q_1 \rangle$ in figure~\ref{fig:streaming} originate in the primary pressure, through $\mathcal{A}$ in equation~\eqref{eq:Q1_factorized_general}. As $\Wor \to 0$, $\kappa_r = \kappa_i$, and the pressure ``diffuses'' along the channel \cite{elbaz2014dynamics,martinez2020start}. As $\Wor$ increases, $\kappa_i$ grows approximately linearly with $\Wor$ while $\kappa_r$ does not, so the pressure becomes a weakly damped wave, and $\Imag[\mathcal{A}]$ is large whenever $\kappa_i$ is close to a multiple of $\pi$, i.e., when a standing wave fits along the channel (figure~\ref{fig:kappa}). Resonances arising from the same balance of fluid inertia and wall elasticity, damped by viscosity, were found for pulsatile flow through a channel with a short elastic membrane in one wall \cite{xu2020resonances}, where the response is that of a single forced oscillator rather than a sequence of standing waves. For $\delta = 0$, the maxima of $\langle Q_1 \rangle$ at larger $\Wor$ lie within $2\%$ of the $\Wor$ values at which $\kappa_i = m\pi$ (thin vertical lines in figures~\ref{fig:streaming} and~\ref{fig:kappa}). The exception is the first maximum for $\gamma = 1.0$, 
for which the pressure profile is too strongly damped for this picture to hold. The maxima at small $\Wor$ for $\gamma = 0.01$ and $0.1$ are not resonances: there, $\kappa_i < \pi$ and $\kappa_r \approx \kappa_i$, so the pressure still diffuses. 

We can estimate the values of $\Wor$ at which $\kappa_i = m\pi$ in closed form. 
For $\Wor \gg 1$, the primary axial flow is plug-like \cite{womersley1955method} outside Stokes layers of thickness $\mathrm{O}(\Wor^{-1})$ on the walls \cite[\S24]{LL87f}, each of which reduces the flow rate by the same amount per unit length of wall, and equation~\eqref{eq:f0_Wo_delta} reduces to
\begin{equation}
    \mathfrak{f}_0(\Wor,\delta) \approx -\frac{\ri}{\Wor^2}\left[1 - \frac{2(1+\delta)\,\re^{-\ri\pi/4}}{\Wor}\right].
    \label{eq:f0_large_Wo}
\end{equation}
For $\delta = 0$, the leading-order term is the large-$\Wor$ limit given in \cite{pande2025reciprocal}. Note that $1+\delta = 2(w+h_0)/(2w)$ is the cross-sectional perimeter divided by twice its width. Then, from equation~\eqref{eq:Pa0_soln}, $\kappa_i \approx \sqrt{(1+\mathscr{T})\gamma}\,[\Wor + (1+\delta)/\sqrt{2}]$ and, to leading order, $\kappa_r \approx \sqrt{(1+\mathscr{T})\gamma}\,(1+\delta)/\sqrt{2}$, so that $\kappa_i = m\pi$ at
\begin{equation}
    \Wor_m \approx \frac{m\pi}{\sqrt{(1+\mathscr{T})\gamma}} - \frac{1+\delta}{\sqrt{2}}, \qquad m = 1, 2, \ldots.
    \label{eq:Wo_m}
\end{equation}
The first term is the inviscid contribution set by fluid inertia and wall compliance alone. Indeed, $\sqrt{(1+\mathscr{T})\gamma}\,\Wor = \omega\ell/c$, where $c = [h_0 p_c/(\rho_f (1+\mathscr{T}) u_c)]^{1/2}$ is the speed of long waves in a compliant conduit \cite{grotberg2004biofluid,utz2011microfluidic}. Thus, $\kappa_i = m\pi$ when the channel length is a multiple of half the wavelength $\Lambda = 2\pi c/\omega$, i.e., $\ell = m\Lambda/2$. The second term accounts for the Stokes layers, which carry less flow and so shorten the wavelength. Sidewalls increase both this correction and the damping in proportion to $1+\delta$, which is why they weaken the peaks of $\langle Q_1 \rangle$ and shift those at $\Wor \gtrsim 5$ to lower $\Wor$ (figure~\ref{fig:streaming}). The peaks at smaller $\Wor$ can shift to higher $\Wor$. For $\Wor_m \gtrsim 4$, the estimate~\eqref{eq:Wo_m} reproduces the values of $\Wor$ at which $\kappa_i = m\pi$, computed from equation~\eqref{eq:Pa0_soln}, to within $2.5\%$, for all $\gamma$ and $\delta$ in figure~\ref{fig:streaming}. It fails for $\Wor_m \lesssim 3$, where the Stokes layers fill the cross-section, and the pressure is strongly damped. Analogous resonances, set by standing shear waves across the conduit, arise in oscillatory flows of viscoelastic fluids \cite{delrio1998enhancement,castrejon2003experimental,yang2020time}, where the elasticity comes from the fluid rather than the wall. Resonances due to both the fluid's and the wall's elasticity were analyzed for a tube whose wall has inertia \cite{torresrojas2020cooperation}.

A sequence of $\langle Q_1 \rangle$ peaks was also reported for a two-dimensional channel bounded by a confined elastic layer \cite{rade2025theory}, where it was noted to be challenging to explain and was associated with the layer's combined foundation model. The present results show that such peaks occur without that model and are standing pressure waves. The combined foundation model further leads to maxima of $\kappa_r$ and $\kappa_i$ themselves with respect to $\Wor$ \cite{rade2025theory}.

Under flow-rate control \cite{pande2025reciprocal,rade2025theory}, the compliance number is still $\beta = u_c/h_0$, but, since $u_c \propto p_c$, it is now set by the flow rate, $\beta = w^3\ell\mu_f q_0/(720 D_b h_0^4)$, while $\Wor$ and $\gamma$ are unaffected. By equation~\eqref{eq:Q1_factorized_general}, the streaming pressure drop is $\langle \Delta P_1 \rangle = -|\mathfrak{C}|^2 \langle Q_1 \rangle_{\rm p}/\hat{Q}$, where $\langle Q_1 \rangle_{\rm p}$ denotes the streaming flow rate under pressure control at the same $\Wor$, $\gamma$, $\delta$, and $\mathscr{T}$, so $\langle \Delta P_1 \rangle$ follows from figure~\ref{fig:streaming} upon multiplication by $-|\mathfrak{C}|^2/\hat{Q}$. Since the amplitude of the primary pressure drop is $|\mathfrak{C}|$ rather than unity, with $\mathfrak{C} \to 1/\hat{Q}$ as $\Wor, \gamma \to 0$ (i.e., $12$ for $\delta = 0$), the expansion now requires $|\mathfrak{C}|\beta \ll 1$, which is more restrictive than under pressure control. A third case, considered in \cite{huang2025oscillatory}, is that of an imposed pressure amplitude with no net flow, $\langle Q_1 \rangle = 0$. The primary flow is then pressure-controlled, so that $\mathfrak{C} = 1$ and $\langle \Delta P_1 \rangle = -\langle Q_1 \rangle_{\rm p}/\hat{Q}$.

In conclusion, using the Lorentz reciprocal theorem, we obtained an expression for the flow rate (or, under flow-rate control, the pressure drop) due to elastoinertial rectification in a weakly deformable three-dimensional channel of arbitrary cross-sectional aspect ratio, in terms of the primary flow alone. The result obviates the need to solve the boundary-value problem for the secondary flow encountered when taking the ``direct'' elastohydrodynamics approach. In the shallow limit, it reduces to quadratures of known functions. For a channel that is not shallow, the contribution of the wall's effective slip remains explicit, while the contribution of advective inertia requires, in addition, the numerical solution of a linear problem on the cross-section for the primary cross-flow. This is inexpensive. All the data in figure~\ref{fig:streaming} were generated in under half an hour on a laptop, whereas direct numerical simulation of the fluid--structure interaction problem \cite{rade2025theory} requires far greater computational resources.

\acknowledgments

We thank Hassan Masoud and Bhargav Rallabandi for extensive discussions on the application of the reciprocal theorem in conjunction with perturbation expansions. 

E.B.\ gratefully acknowledges support from the Israel Science Foundation (Grant No.\ 1942/23). S.D.P.\ and I.C.C.\ acknowledge partial support from the U.S.\ National Science Foundation (Grant No.\ CMMI-2029540) during the initial stages of this work.

\section*{Declaration of AI use} I.C.C.\ used Claude (Anthropic; Fable 5.1 and 5.2, October--December 2026) to generate the TikZ code for figure~\ref{fig:schematic} from his previous line drawings, to elicit clarity and conciseness edits to the text and equations, to verify intermediate results (in an adversarial capacity, i.e., prompted to ``find an error''), and to prototype the numerical code based on examples from I.C.C.'s own prior work. I.C.C.\ then used Claude Code (Opus 5.5 and 5.6, October--December 2026) to write the FEniCSx code that solves the cross-sectional problem and to update I.C.C.'s previous Jupyter notebook used for post-processing and visualization. I.C.C.\ verified all derivations and computational results and is responsible for this content.

\section*{Data availability} The code and data used to produce the results and figures in this paper are available as a Jupyter notebook in the \texttt{soft-hydraulic-ale-fsi} repository at \url{https://github.com/ichristov/soft-hydraulic-ale-fsi/blob/main/theory_oscillatory/oscillatory_FSI_channel_RT_3D.ipynb}, archived on Zenodo \cite{christov2026softhydraulic}.

\appendix

\section{The primary cross-flow}
\label{app:primary_crossflow}

Evaluating the advective contribution in equation~\eqref{eq:recipro_lubri_dimless_order_beta_averaged} requires the primary \emph{cross-flow} components $V_{X,0}$ and $V_{Y,0}$. For arbitrary $\delta$, continuity alone does not determine them. At leading order, the pressure $P_0$ is uniform over the cross-section, so the $X$- and $Y$-momentum equations place no constraint on the cross-flow. Its unsteady inertia and viscous stresses are instead balanced by a pressure correction, $\epsilon^2 \mathcal{P}(X,Y,Z,T)$. Then, the amplitudes (with $\mathcal{P} = \Real[\mathcal{P}_a \re^{\ri T}]$) obey the cross-sectional problem
\begin{subequations}\label{eq:crossflow_problem}
\begin{empheq}[left=\empheqlbrace]{align}
    \ri\Wor^2 V_{X,0,a} &= -\delta \frac{\partial \mathcal{P}_a}{\partial X} + \nabla_\delta^2 V_{X,0,a}, \label{eq:crossflow_mom_X}\\
    \ri\Wor^2 V_{Y,0,a} &= - \frac{\partial \mathcal{P}_a}{\partial Y} + \nabla_\delta^2 V_{Y,0,a}, \label{eq:crossflow_mom_Y}\\
    \delta \frac{\partial V_{X,0,a}}{\partial X} + \frac{\partial V_{Y,0,a}}{\partial Y} &= \kappa^2\, \mathfrak{G}(X,Y)\, P_{0,a}(Z), \label{eq:crossflow_cont}\\
    V_{X,0,a} = V_{Y,0,a} &= 0 \quad \text{on } Y = 0 \text{ and } X = \pm 1/2, \label{eq:crossflow_bc_rigid}\\
    V_{X,0,a} = 0, \quad V_{Y,0,a} &= \ri\gamma\,\mathcal{U}(X)\, P_{0,a}(Z) \quad \text{on } Y = 1, \label{eq:crossflow_bc_top}
\end{empheq}
\end{subequations}
having used equations~\eqref{eq:Vza0_soln_3D} and \eqref{eq:Pa0_soln} in equation~\eqref{eq:crossflow_cont}. The boundary conditions are no slip on the rigid walls~\eqref{eq:crossflow_bc_rigid} and the kinematic condition on the top wall~\eqref{eq:crossflow_bc_top}, which follows from equations~\eqref{eq:kinematic_bc_hatVyY1} and \eqref{eq:Ua0_soln}. They determine $\mathcal{P}_a$ up to an additive constant. Since the right-hand side of the continuity equation~\eqref{eq:crossflow_cont} and the wall velocity are both proportional to $\ri\gamma P_{0,a}(Z)$, the solution has the form $\{V_{X,0,a}, V_{Y,0,a}\} = \ri\gamma P_{0,a}(Z) \{W_X, W_Y\}$, where $W_X$ and $W_Y$ depend on $(X,Y)$ and on $\Wor$, $\delta$, and $\mathscr{T}$, but not on $\gamma$. This problem does not admit a simple closed-form solution. We solve it numerically by the finite element method, in a complex-valued mixed velocity--pressure formulation with Taylor--Hood elements \cite{boffi2013mixed}, using FEniCSx \cite{baratta2023dolfinx,scroggs2022basix}, once for each $(\Wor,\delta,\mathscr{T})$. The pressure correction $\mathcal{P}_a$ is computed because it enforces continuity in the cross-section, but it is then discarded, since it does not enter equation~\eqref{eq:recipro_lubri_dimless_order_beta_averaged}.

In terms of $W_X$ and $W_Y$, the function $\mathfrak{F}$ introduced in equation~\eqref{eq:Q1_factorized_general} is
\begin{multline}
    \mathfrak{F}(\Wor,\delta,\mathscr{T}) = -\frac{1}{2}\int_{-1/2}^{+1/2} \left.\frac{\partial \hat{V}_Z}{\partial Y}\right|_{Y=1} \mathcal{U} \left(\left.\frac{\partial \mathfrak{G}}{\partial Y}\right|_{Y=1}\right)^{\!*} \rd X \\
    - \frac{\ri\Wor^2}{2}\int_0^1 \int_{-1/2}^{+1/2} \left[ \frac{(1+\mathscr{T})\,|\mathfrak{G}|^2}{\mathfrak{f}_0} - \delta W_X \frac{\partial \mathfrak{G}^*}{\partial X} - W_Y \frac{\partial \mathfrak{G}^*}{\partial Y} \right] \hat{V}_Z \,\rd X \rd Y,
    \label{eq:F_general}
\end{multline}
where the first term is the contribution of effective slip and the second is that of advective inertia.

We verified the solver \cite{christov2026softhydraulic} against a manufactured solution, with the error converging at third order. The computed cross-flow satisfies continuity to within about $10^{-11}$ of the source term, doubling the mesh resolution changes $\langle Q_1 \rangle$ by less than $10^{-7}$ over the range of figure~\ref{fig:streaming}, and evaluating the advective integral as written or after integrating by parts gives the same value to within about $3\times10^{-7}$. As $\delta \to 0$, $\langle Q_1 \rangle$ approaches the shallow limit linearly in $\delta$.

\begin{figure}[t]
    \centering
    \includegraphics[width=0.9\linewidth]{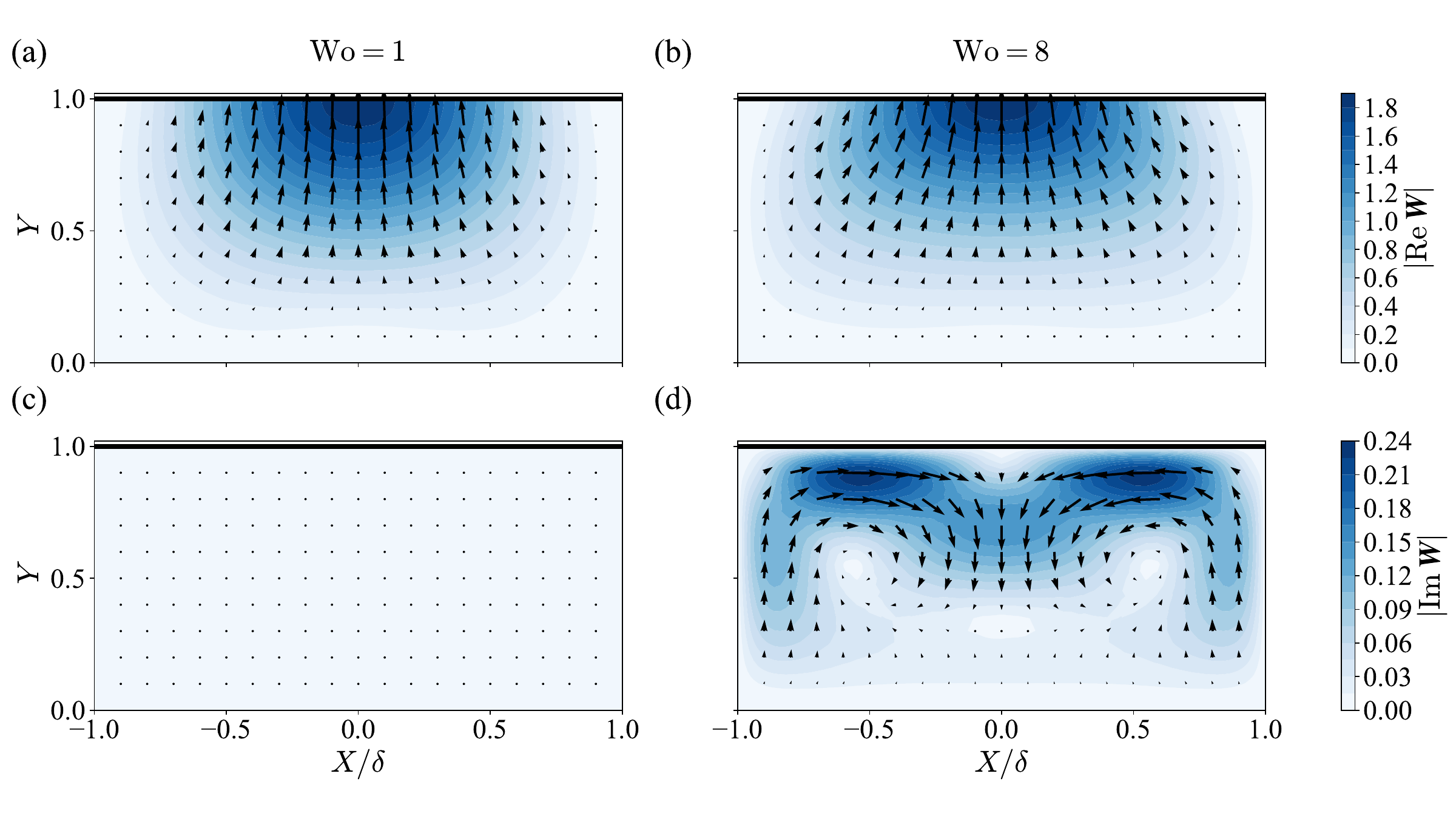}
    \caption{The cross-flow $\boldsymbol{W} = (W_X, W_Y)$ in the cross-section of a channel with $\delta = 0.5$ and $\mathscr{T} = 0$, for (a,c) $\Wor = 1$ and (b,d) $\Wor = 8$. Top: $\Real[\boldsymbol{W}]$, the part of the cross-flow in phase with $\ri\gamma P_{0,a}$; bottom: $\Imag[\boldsymbol{W}]$, the part in quadrature. Color shows the magnitude (common scale in each row); arrows show the direction. The cross-section is drawn to scale, with horizontal coordinate $X/\delta$; the thick line marks the deforming top wall $Y = 1$, where $W_Y = \mathcal{U}(X)$. At $\Wor = 1$, the cross-flow is nearly in phase with $\ri\gamma P_{0,a}$ ($\Imag[\boldsymbol{W}] \approx \boldsymbol{0}$). At $\Wor = 8$, the out-of-phase part, strongest near the deforming wall, forms recirculation cells.}
    \label{fig:spanwise}
\end{figure}

Figure~\ref{fig:spanwise} shows $(W_X, W_Y)$ for $\delta = 0.5$. It is driven by the moving top wall and by the mass source in the continuity equation~\eqref{eq:crossflow_cont}. The structure resembles that of boundary-driven acoustic streaming \cite{bruus2012acoustofluidics2,nama2017acoustic} and of the transverse flows in tubes with oscillating walls \cite{padmanabhan1987three,heil2006transverse}, with Stokes layers on the walls and recirculation in the interior, except that here the cross-flow is a primary, oscillatory field driven by the mass flux through the deforming wall, and it enters the steady flow only through the advective term of equation~\eqref{eq:recipro_lubri_dimless_order_beta_averaged}.

\bibliography{literature}

\end{document}